\documentclass[aps,prl,twocolumn,floatfix,10pt,amssymb,amsfont,amsmath,superscriptaddress,float,longbibliography]{revtex4-2}
\usepackage{graphicx}
\usepackage{dcolumn}
\usepackage{bm}
\usepackage{color}
\usepackage[normalem]{ulem} 

\usepackage{hyperref}
\usepackage[export]{adjustbox}

\newcommand{\vsig}[0]{\tilde{\sigma}}
\newcommand{\vmu}[0]{\tilde{\mu}}
\begin{document}

\preprint{APS/123-QED}

\title{Building the Maldacena-Ludwig Wall by Condensing Twist Fields}

\author{Boris De Vos}
\thanks{Boris.DeVos@UGent.be}
\affiliation{Department of Physics and Astronomy, Ghent University, Krijgslaan 299, 9000 Gent, Belgium}
\author{Tokiro Numasawa}
\affiliation{Institute for Solid State Physics, The University of Tokyo, Chiba, 277-8581, Japan}
\author{Masataka Watanabe}
\affiliation{Faculty of Science, The University of Tokyo, Tokyo 113-0033, Japan}
\author{Atsushi Ueda}
\affiliation{Department of Physics and Astronomy, Ghent University, Krijgslaan 299, 9000 Gent, Belgium}

\date{\today}

\begin{abstract}
    At the Maldacena--Ludwig (ML) wall, an incoming fermion in a single flavour is reflected as a twisted-sector excitation carrying fractional charges in all four flavours.
    This boundary condition arises in the two-channel Kondo problem and in Callan--Rubakov monopole scattering with $N_f=4$.
    We realise this wall on the lattice as an interface between a critical free-fermion region and a gapped phase induced by twist-field condensation.
    We choose the condensate that opens the gap so that its unbroken symmetries enforce the desired relation between incoming and outgoing charges.
    We first illustrate the construction for a single Dirac flavour and show that condensing either fermion bilinears or twist fields can produce flavour-changing reflection with integer charges for two-flavour cases.
    Realising the ML wall in this construction requires a relevant perturbation built from twist fields that are non-local in the original fermionic variables.
    Numerical simulations of scattering from the resulting interface reproduce the desired half-integer charges.
\end{abstract}

\maketitle

\paragraph{Introduction.}
When an electron scatters off an interface, we are not surprised to see an electron come back.
When a hole returns, we understand this as Andreev reflection~\cite{Andreev_1965}.
However, what happens if neither an electron nor a hole returns?
Even worse, what if nothing seems to scatter back?
This scenario occurs in several impurity problems, most notably the two-channel Kondo problem.
Electrons of all four flavours seem to vanish when they scatter off the Kondo boundary~\cite{Affleck_1991,Affleck_1993}.
A related puzzle arises in fermion scattering off a magnetic monopole~\cite{Rubakov1981,Rubakov1982,CallanDisappearing1982,CallanDyon1982,Callan1983,CallanSMatrix1984}.
The fermion-rotor model and boundary conformal field theory provided early ways to describe this scattering~\cite{Polchinski1984,CallanDas1983,AffleckSagi1994}.
For four flavours, Maldacena and Ludwig resolved the unitarity paradox by showing that an incoming electron of any flavour scatters into a spinor~\cite{Maldacena_1997}.
In the spinor basis, the scattering is linear again, $\phi_L^a = \pm \phi_R^a$~\cite{TongTurner2020}.

In the effective two-dimensional description of monopole scattering, the outgoing spinor lives in a twisted sector~\cite{HamadaKitaharaSato2022,vanBeestEtAl2025,CordovaEtAl2026}.
Recent work has explored the outgoing state in the continuum~\cite{AriasTamargoEtAl2026Boundaries,AntinucciEtAl2026,WeiZheng2026,AriasTamargoEtAl2026Scattering,OhmoriEtAl2026,KitanoMatsudo2022,CsakiEtAl2022Pairwise,Brennan2023HigherCharge,CsakiEtAl2023Dressed,Khoze2023,Brennan2024NewSolution,LoladzeOkui2025,GengWang2026,vanBeestEtAl2024StandardModel,CsakiEtAl2024Instantons,BogojevicBurgess2024,HookRistow2025,BrennanGrewalYang2025,BrennanWangXiao2024,LoladzeOkuiTong2026,KoundourosTong2026,CraigSehayek2026,Tong2026MonopoleScattering}, with related examples on the lattice and on a quantum computer~\cite{UedaEtAl2026Transmission,OBrienEtAl2026}.

We pose two general questions to understand this paradox from the point of view of the boundary condition.
Given a boundary condition for any number of electron flavours, can we predict how the electrons scatter?
For free Dirac fermions, one starting point is to describe the boundary condition through its preserved chiral symmetries~\cite{SmithTong2020}.
Conversely, given just the scattering process, can we realise a boundary condition that produces the desired behaviour?
The latter is the question we face when tackling the Maldacena--Ludwig (ML) wall, since we know exactly how incoming electrons scatter into spinors carrying fractional charges $\pm \tfrac12$ in each of the four flavours.
The outgoing wavepackets have been studied in the continuum and in a fermionic Villain lattice model~\cite{TachikawaTsujiWatanabe2026,NumasawaTsujiWatanabe2026}.

In this Letter, we provide a mechanism to answer this question and use it to build boundary conditions that display multi-flavour scattering with fractional charges.
We do this by interpreting these boundary conditions as interfaces between a conformal field theory (CFT) and a massive phase, which can be a symmetry-protected topological (SPT) phase, as in the one-flavour lattice Andreev wall~\cite{UedaEtAl2026Andreev}.
We obtain the massive phase through condensation driven by a relevant perturbation.
By choosing these perturbations according to the expected outgoing $\mathsf{U}(1)$ vector charges, we reverse-engineer an interface that produces the desired scattering behaviour.
We show this for $N_f$ Dirac fermion flavours, starting with one and building up to the four-flavour ML wall.
To capture the semitonic nature of the scattering, we construct a lattice representation of the ML wall using twist fields.
We show that these fields are necessary in our construction to reproduce the fractional outgoing charges.

\begin{figure}[t]
    \centering
    \includegraphics[width=0.5\linewidth]{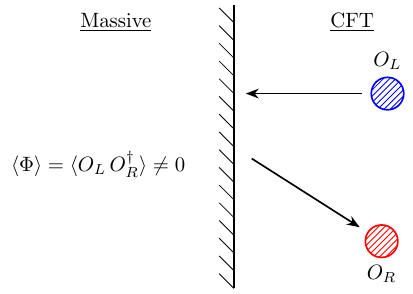}
    \caption{The relevant operator $\Phi$ written as a bilinear of the incoming particle $O_L$ and outgoing particle $O_R$.
    This produces a boundary condition for which $O_L$ precisely scatters to $O_R$.
    This is a special case of the field pinning argument given in the main text, where the operator $\Phi$ decomposes to a (fermion) bilinear.}
    \label{fig:OLORscattering}
\end{figure}

\paragraph{Condensation and relevant perturbations.}
For a consistent theory, the CFT-SPT interface must preserve the symmetry of a gapped phase.
We are interested in the IR fixed point behaviour, so the Hamiltonian we consider is
\begin{align}
    H = H_\text{CFT} - g\int_0^{L_m} dx \Phi(x), 
\end{align}
where $\Phi(x)$ is a relevant perturbation which gaps out the CFT and forms the massive phase of length $L_m$.
Every Dirac flavour induces its own Dirac CFT, which in the free theory are all decoupled.
Boundary conditions of interest here are the ones which either preserve the vector charge $\mathsf{U(1)_V}$ or axial charge $\mathsf{U(1)_A}$, which we call \textit{normal} and \textit{Andreev} walls from this point on.
We will refer to the reflection in the same way.

The question remains: how do we easily realise an interface with a certain symmetry, such that the scattering nature off this interface is known à priori?
The answer is simple when the scattering process can be written in terms of fermion operators, and is illustrated in Figure \ref{fig:OLORscattering}.
We represent our incoming particle as some operator $O_L$, and wish this particle to scatter to $O_R$.
To do this, we simply gap the CFT with a relevant perturbation $\Phi$ of the form $O_L O_R^\dagger + \text{h.c.}$.
We occasionally drop the h.c.; it is implicit in further discussions.
For example, we wish to scatter an incoming (left-moving) electron $\psi_L^\dagger$ to an outgoing (right-moving) electron $\psi_R^\dagger$.
The to-be condensed operator is then just the (complex) fermion mass bilinear $\psi_L^\dagger \psi_R$.
Any fermion bilinear has a scaling dimension $\Delta = 1$ and is thus a relevant operator.

However, this picture is incomplete, as the ML wall cannot be obtained this way; we cannot write down a fermion bilinear $O_L O_R^\dagger$ where we literally read off incoming electrons scattering to non-local twist fields with a fractional charge such as the spinors.
To compensate for this, we must generalise how to view this picture; the operator $\Phi$ by itself is not the origin of the scattering behaviour, but rather its expectation value.
Notably, once $\Phi$ is condensed, it pins some field to some value, and it is this pinning which drives the nature of the resulting interface.
This field pinning is most naturally explained using bosonisation \cite{Tomonaga_1950, Senechal_1999, Giamarchi_2003}.
For $N_f$ Dirac fermions, each decomposes into chiral fermions which we bosonise to chiral bosonic fields, $\psi_{R/L}^a \sim \kappa_a e^{i\phi_{R/L}^a}$ with $\kappa_a$ the Klein factor, and then form compact bosonic fields
\begin{align*}
    \varphi^a = \frac{1}{2}\left(\phi_R^a - \phi_L^a \right), \quad \theta^a = -\frac{1}{2}\left( \phi_R^a + \phi_L^a \right).
\end{align*}
$a \in 1, \dots, N_f$ labels the Dirac flavour.
We show that the scattering behaviour is fixed by the pinning of these bosonic fields.
For $N_f = 1$ this is quite simple: say the interface is at $x = 0$.
We can then either pin $\varphi(0) = \varphi_0$ or $\theta(0) = \theta_0$ depending on the condensate.
In the bosonised language, an incoming probe particle and resulting outgoing particle can be written as
\begin{align*}
    O_L = e^{-iQ_\mathrm{in} \phi_L} \rightarrow O_R = \begin{cases}
        e^{2iQ_\mathrm{in} \varphi_0}e^{-iQ_\mathrm{in} \phi_R}, &\varphi \text{ pinned},\\
        e^{2iQ_\mathrm{in} \theta_0}e^{iQ_\mathrm{in} \phi_R}, &\theta \text{ pinned},
    \end{cases}
\end{align*}
where $Q_\mathrm{in} \in \tfrac12 \mathbb{Z}$ is the charge of the incoming chiral operator.
The amplitude of this process is $\langle O_L O_R^\dagger\rangle \propto \langle e^{2iQ_\mathrm{in}\varphi}\rangle$ (or with $\theta$).
Once $\varphi$ is pinned, $\langle e^{2iQ_\mathrm{in}\varphi}\rangle \neq 0$ for every $2Q_\mathrm{in} \in \mathbb{Z}$, and similarly for $\theta$.
No matter which harmonic of the field, say $\cos n\varphi$, does the pinning, the outgoing particle is fixed \footnote{Importantly, this is a statement about the vertex operator.
For example, for $Q_\mathrm{in} = \pm 1$ and $\varphi$ pinning we get $\langle e^{\pm 2i\varphi} \rangle \neq 0$, which is the complex mass bilinear.
Depending on the value of $\varphi_0$, the condensate then sits in one or the other real component.
We know in both cases the scattering nature is the same: here, the electron is fully reflected.}.
We interpret $O_R \propto e^{-iQ_\mathrm{out}\phi_R}$ as well, and read off that $\varphi$ pinning gives $Q_\mathrm{out} = Q_\mathrm{in}$, but an additional sign flip for $\theta$.

Importantly, the probe $O_L$ with charge $Q_\mathrm{in}$ is independent of the harmonic $n$ which does the pinning.
In the special case of $n = 2Q_\mathrm{in}$ for one flavour, though, the condensed operator itself is $O_LO_R^\dagger$, the literal picture of Figure \ref{fig:OLORscattering}.
However, this argument predicts that $n = 1$ provides a condensate, now of twist fields, which generates the same scattering process.
In this single-flavour case, pinning any harmonic of $\varphi$ preserves the $\mathsf{U(1)}$ vector charge $Q_V$, while that for $\theta$ preserves the axial charge $Q_A$. 

The case of multiple Dirac flavours is more subtle.
To fully gap the system, $N_f$ linearly independent combinations of multiple twist fields need to be condensed.
For intra-flavour scattering processes, the systems clearly decouple, and the fields are pinned based on which charges are preserved separately, e.g. $\cos \varphi^1 + \cos \varphi^2$ for intra-flavour normal scattering which preserves $Q_V^1$ and $Q_V^2$.
For cross-flavour ones, the form of the condensate is more complicated, since linear combinations of vector charges are preserved but relative charges not.
This requires pinning linear combinations of both $\varphi$ and $\theta$ fields.
The details are worked out in the supplemental material~\footnote{See Supplemental Material [url] for this derivation, which includes \cite{yellowbook, Maldacena_1997, SmithTong2020, Fabrizio_1995}.}. For $N_f = 2$ we just mention which condensates we use, while for the ML wall we hint at how the derivation works through triality.

\paragraph{Lattice setup.}
The above arguments are fully field-theoretical; we wish to realise these chiral boundary conditions through condensation on the lattice \cite{UedaEtAl2026Andreev}.
This requires lattice representations of the Dirac fermions, their bosonic counterparts and the twist fields.
We thus work in the spin representation through a Jordan--Wigner (JW) transformation, introducing Pauli matrices $\{X, Y, Z\}$.
Our starting point is $N_f$ Dirac fermions hopping freely, such that the unperturbed bulk Hamiltonian is $N_f$ decoupled Dirac chains,
\begin{align}\label{eq:bulkhamiltonian}
    \begin{aligned}
    H_0 &= -t\sum_{a=1}^{N_f}\sum_{j=1}^{L_c+L_m-1}(c^\dagger_{j,a} c_{j+1,a} + \text{h.c.})\\
    &\stackrel{\text{JW}}{=} \frac{t}{2}\sum_{a=1}^{N_f}\sum_{j=1}^{L_c+L_m-1} (X_j^aX_{j+1}^a + Y_j^a Y_{j+1}^a),
    \end{aligned}
\end{align}
where we set the Fermi momenta at $\pm \tfrac{\pi}{2}$, so $\varepsilon_k = -2t\cos k, \, t>0$, such that left-movers sit at $k = -\tfrac{\pi}{2}$.
The initial gapless region spans over the entire system of length $L = L_c + L_m$, where $L_c$ is the system size to the right of the interface which remains critical.
Throughout all simulations, we set the monopole region $L_m$ to be as minimal as possible while converging to the fixed-point behaviour.
We use $a, b$ to denote Dirac flavour labels when there are multiple to consider.
We also always consider single electrons as probes, so $Q_\mathrm{in}^a = 1$ for one flavour; the supplemental material illustrates an example of a twist probe for $N_f = 1$.

We start with $n = 2$ $\varphi/\theta$ pinning, where the condensate is read off through the scattering process.
The normal reflection from electron $a$ to electron $b$ here is obtained through a fermion mass bilinear $\sum_{a\neq b}\psi_L^{a\dagger} \psi_R^b + \mathrm{h.c.}$. 
For $N_f = 1, 2$ which we study, the mass condensates are
\begin{align}\label{eq:massbilinear1}
     H_\text{mass}^1 &= g\sum_{j=1}^{L_m}(-1)^j c^\dagger_jc_j \stackrel{\text{JW}}{=} \frac{g}{2}\sum_{j=1}^{L_m}(-1)^j (1 + Z)_j,\\
     H_\text{mass}^2 &= g\sum_{j=1}^{L_m}(-1)^j\left(c^\dagger_{j,1}c_{j,2} + \text{h.c.}\right) \notag \\
     &\stackrel{\text{JW}}{=} \frac g2\sum_{j=1}^{L_m}(-1)^j\mathcal{P}_j^{12}\left(X^1X^2 + Y^1Y^2\right)_j \label{eq:massbilinear2}
\end{align}
with $\mathcal{P}_j^{12} = \left(\prod_{k=1}^{j-1}Z_k^{1}Z_k^{2} \right)$ the product of JW strings.
For the two-flavour case, we restrict ourselves to the multi-flavour condensate, as the inter-flavour one fully decouples the systems.

Similarly, Andreev reflection to a hole is obtained through a superconducting pairing term $\sum_{a,b} \epsilon_{ab}\psi_L^{a\dagger} \psi_R^{b\dagger} + \mathrm{h.c.}$ with $\epsilon_{ab}$ the Levi--Civita tensor.
The condensates here are
\begin{align}\label{eq:andreevbilinear1}
    H_\text{Andreev}^{1} &= -\Delta \sum_{j=1}^{L_m-1}(c^\dagger_j c^\dagger_{j+1} + \text{h.c.}) \notag \\
    &\stackrel{\text{JW}}{=} \frac{\Delta}{2}\sum_{j=1}^{L_m-1} (X_jX_{j+1} - Y_j Y_{j+1}), \\
    H_\text{Andreev}^{2} &= -\Delta\sum_{j=1}^{L_m}\left(c^\dagger_{j,1}c^\dagger_{j,2} + \text{h.c.}\right) \notag \\
    &=\stackrel{\text{JW}}{=} \frac\Delta2\sum_{j=1}^{L_m}\mathcal{P}_j^{12}\left(X^1X^2 - Y^1Y^2\right)_j, \label{eq:andreevbilinear2}
\end{align}
where we restrict ourselves to the on-site term for $N_f = 2$.
The supplemental material gives the most general mass and Andreev condensates.

Now we write the $n = 1$ condensates.
The supplemental material works out the bosonisation procedure to get the lattice representations of these twist fields, which are
\begin{align}\label{eq:lattice_twist_operators}
    \begin{aligned}
    (e^{\mp i \varphi^a})_j &\equiv V_{\varphi^a, j}^{(\pm)} = (-1)^j\left(\prod_{k=1}^{2j-1}Z_k^a \right)(1\mp iZ^a)_{2j}, \\
    (e^{\pm i \theta^a})_j &\equiv V_{\theta^a, j}^{(\pm)} = (-1)^j S_j^{a, \pm},
    \end{aligned}
\end{align}
whose scaling dimensions are $\tfrac{1}{8}$ per Dirac flavour.
The actual terms to condense are e.g. $\cos(\sum_a s_a \varphi^a)$, $s_a = \pm 1$, which follows from taking the real part of $\prod_a e^{is_a\varphi^a}$.

To simulate the scattering dynamics, we use matrix product states (MPS) \cite{White_1992, Verstraete_2008, Vancraeynest_2026}.
The ground state is gotten with the density matrix renormalisation group (DMRG) algorithm, and time evolution of the Gaussian wavepacket on top of the ground state is done with the time-dependent variational principle (TDVP) algorithm \cite{Haegeman_2011}.
We measure the $\mathsf{U(1)}$ vector and axial charge densities \cite{Chatterjee_2024}
\begin{align*}
    q_{V,j}^a = c^\dagger_jc_j - \tfrac12, \quad q_{A,j} = -\tfrac{i}{2}(c_j^\dagger c_{j+1} - c^\dagger_{j+1}c_j)
\end{align*}
of the wavepacket to detect the nature of the scattering process.
More information on the MPS simulations can be found in the supplemental material.

\paragraph{Single-flavour analysis.}

\begin{figure}[t]
    \centering
    \includegraphics[width=\linewidth]{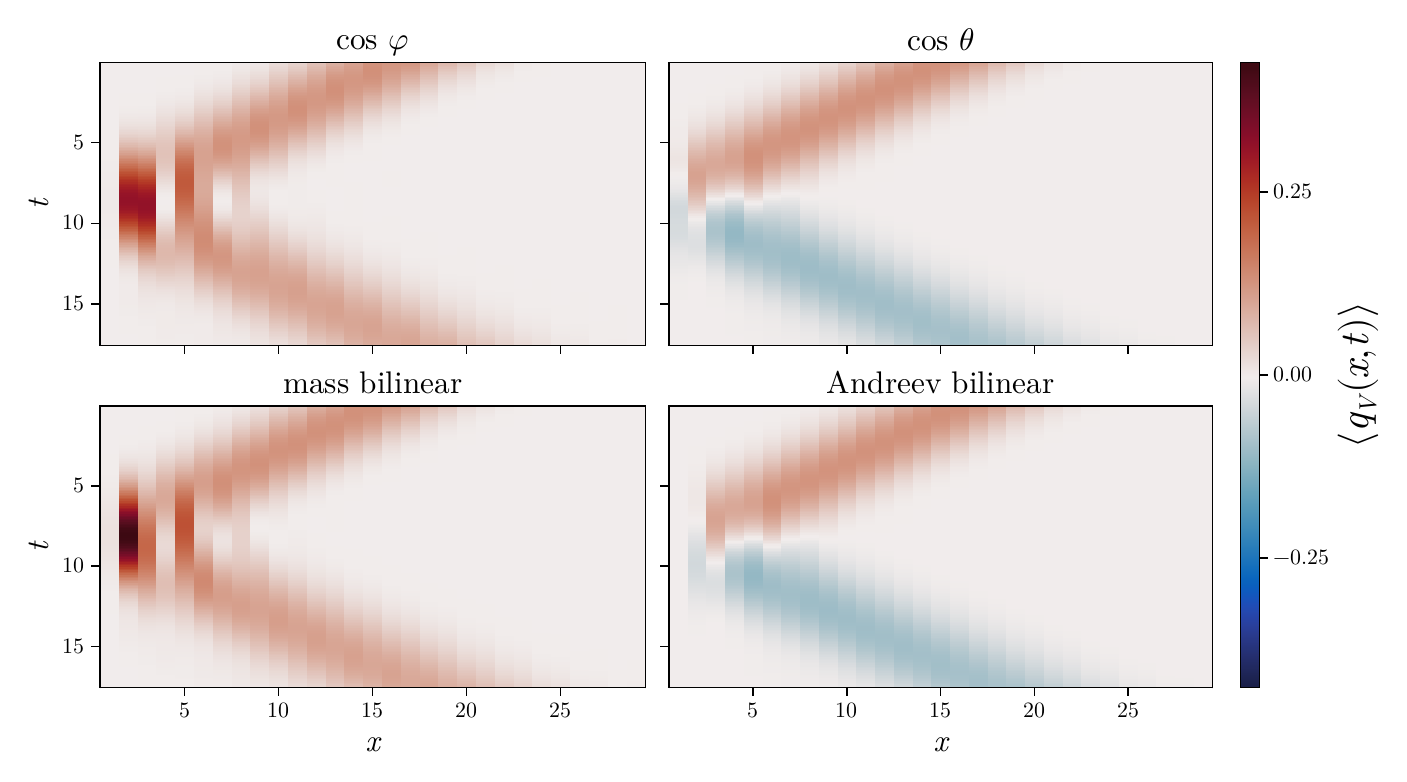}
    \caption{Scattering of an electron wavepacket off normal or Andreev walls realised either through twist fields (first row) or fermion bilinears (second row).
    The single-flavour pinning argument predicts that regardless of the harmonic of $\varphi$ or $\theta$, the scattering behaviour is the same.
    We see that that is the case: $\varphi$ pinning through either $H_\mathrm{cos \, \varphi} \sim e^{i\varphi}$ (Eq. \ref{eq:1flavour_cosphi}) or $H_\mathrm{mass}^1 \sim e^{2i\varphi}$ (Eq. \ref{eq:massbilinear1}) produce identical scattering processes.
    The same holds for $\theta$ pinning through $H_\mathrm{cos \, \theta} \sim e^{i\theta}$ (Eq. \ref{eq:1flavour_costheta}) or $H_\mathrm{Andreev}^1 \sim e^{2i\theta}$ (Eq. \ref{eq:andreevbilinear1}).}
    \label{fig:1flavour_allheatmaps}
\end{figure}

Starting with just one Dirac flavour, we first condense the fermion mass and Andreev bilinears in Eqs. \ref{eq:massbilinear1} and \ref{eq:andreevbilinear1}, respectively.
The second row of Figure \ref{fig:1flavour_allheatmaps} shows the evolution of the vector charge density of the electron wavepacket.
Indeed, we see that the vector charge is preserved for the mass condensate, while it flips sign for the superconducting pairing condensate.
We do not plot the axial charge density, though we confirm that this charge flips for the former and is preserved for the latter \cite{UedaEtAl2026Andreev}.

We now condense the twist field operators $\cos \varphi$ and $\cos \theta$, which read off from Eq. \ref{eq:lattice_twist_operators} are
\begin{align}\label{eq:1flavour_cosphi}
    H_\mathrm{\cos \varphi} &= -\lambda_\varphi \sum_{j=1}^{\lfloor L_m/2\rfloor}(-1)^j\prod_{k=1}^{2j-1}Z_k,\\
    H_\mathrm{\cos \theta} &= -\lambda_\theta \sum_{j=1}^{L_m}(-1)^jX_j.\label{eq:1flavour_costheta}
\end{align}
The top row of Figure \ref{fig:1flavour_allheatmaps} confirms the pinning argument: where $ \varphi$ is pinned, the vector charge is preserved, while where $\theta$ is pinned this flips sign, regardless of the harmonic $n$.
Likewise, the axial charge densities indicate the opposite.
There is a slight difference due to the minimal monopole region needed for fixed-point behaviour.
For all cases here, though, this is the minimal one possible.

\paragraph{Two Dirac fermions.}

\begin{figure}[t]
    \centering
    \includegraphics[width=\linewidth]{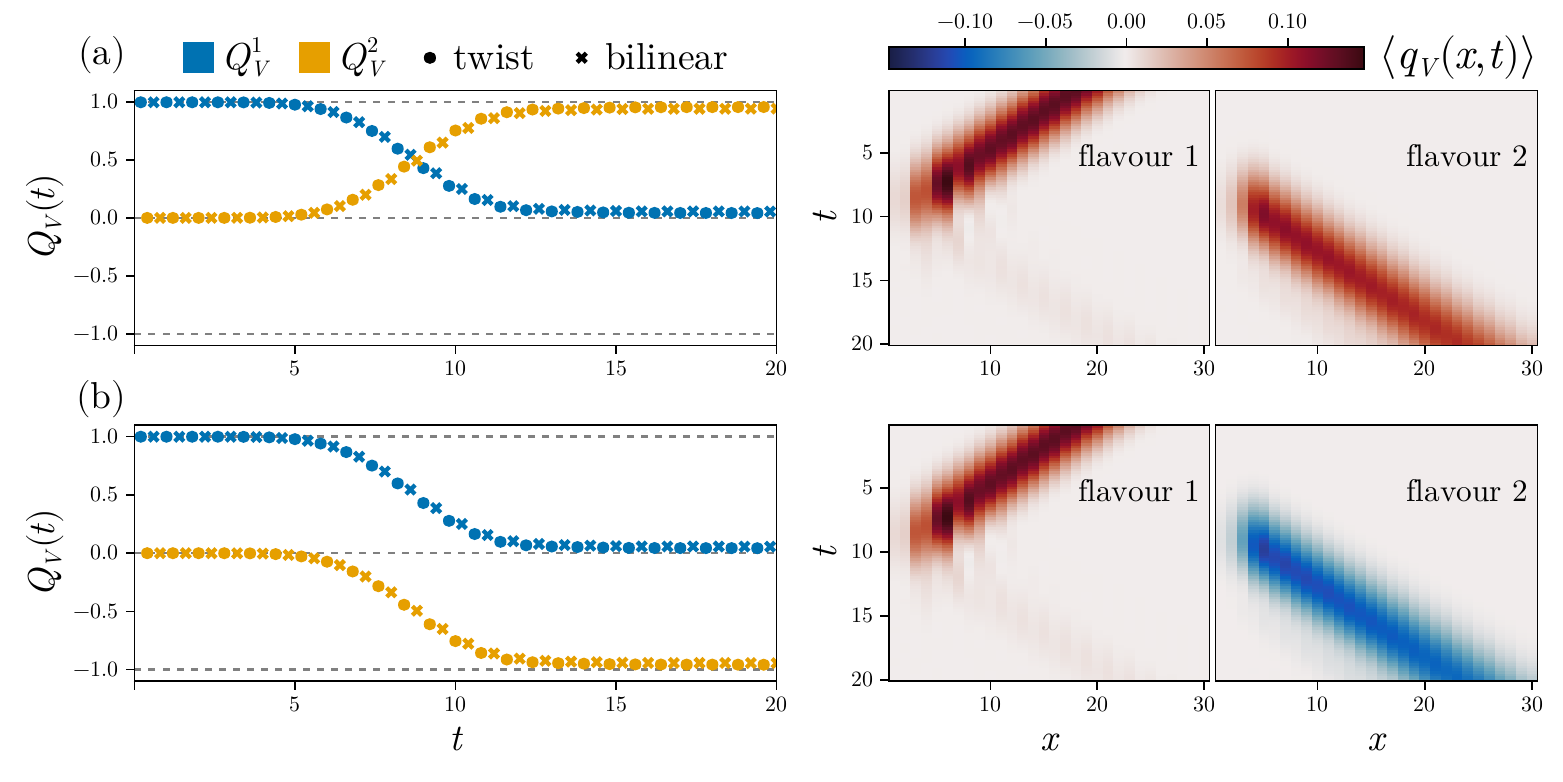}
    \caption{
    (a) Scattering of a flavour-1 electron wavepacket off a $N_f = 2$ cross-flavour normal wall, generated either directly with twist fields $\cos(\varphi^1+\varphi^2) + \cos(\theta^1 - \theta^2)$ (Eq. \ref{eq:2flavour_twistcondensates}) or with fermion mass bilinears $\sum_{a\neq b} \psi_L^{a\dagger} \psi_R^b + \mathrm{h.c.}$ (Eq. \ref{eq:massbilinear2}).
    The total $\mathsf{U(1)}$ vector charges are shown on the left, where circles denote the twist condensate and crosses denote the fermion bilinear condensate; they are shown alternately for clarity.
    The right panels show the vector charge densities of both Dirac flavours specific to the twist condensate results.
    We see that the normal wall produces a flavour-2 electron wavepacket after scattering for both the twist and bilinear condensates.
    (b) The same, now with an Andreev wall generated with twist fields $\cos(\varphi^1 - \varphi^2) + \cos(\theta^1 + \theta^2)$ (Eq. \ref{eq:2flavour_twistcondensates}) or fermion superconducting bilinears $\sum_{a,b} \epsilon_{ab}\psi_L^{a\dagger} \psi_R^{b\dagger} + \mathrm{h.c.}$ (Eq. \ref{eq:andreevbilinear2}).
    The Andreev wall here scatters the flavour-1 electron to a flavour-2 hole.
    }
    \label{fig:2flavour_allcondensates}
\end{figure}

We repeat the single-flavour analysis now for $N_f = 2$, starting with the cross-flavour fermion bilinears in Eqs. \ref{eq:massbilinear2} and \ref{eq:andreevbilinear2}, where the pinning argument predicts a scattering of electron 1 to electron (hole) 2 and vice versa.
The left panels of Figure \ref{fig:2flavour_allcondensates} (a,b) show this for a flavour-1 electron, where the total $\mathsf{U(1)_V}$ charge is plotted.
Figure \ref{fig:2flavour_allcondensates} (a) corresponds to the normal wall, and (b) to the Andreev wall.
In particular, the crosses represent the bilinear results, which indeed match the prediction: the normal wall generated through the mass bilinear (Eq. \ref{eq:massbilinear2}) scatters electron 1 to electron 2, while with the Andreev bilinear (Eq. \ref{eq:andreevbilinear2}) a flavour-2 hole is reflected back from the wall.

The circles in the same figure show the results for the same setup with the twist condensates $\cos(\varphi^1 + \varphi^2) + \cos(\theta^1 - \theta^2)$ for normal reflection, and $\cos(\varphi^1 - \varphi^2) + \cos(\theta^1 + \theta^2)$ for Andreev reflection; the derivation of these is explained in the supplemental material \footnote{Even without the whole derivation, one can intuitively derive these twist condensates.
Specifically for cross-flavour normal reflection, one sees that $\cos(\varphi^1 + \varphi^2)$ preserves the total vector charge $Q_V^1 + Q_V^2$.
However, this process should also change the relative charge from $+1$ to $-1$.
$\cos(\theta^1 + \theta^2)$ exactly breaks the conservation of $Q_V^1 - Q_V^2$.
The derivation in the supplemental material, resting on the pinning argument, is completely identical to this kind of argument.}.
The lattice realisations of these condensates are
\begin{align}\label{eq:2flavour_twistcondensates}
    \begin{aligned}
        H_{\cos(\varphi^1 \pm \varphi^2)} &= \frac{\lambda_\varphi}{2}\sum_{j=1}^{\lfloor L_m/2 \rfloor}\mathcal{P}_j^{12}(1 \mp Z^1Z^2)_{2j}, \\
        H_{\cos(\theta^1 \pm \theta^2)} &= \frac{\lambda_\theta}{2}\sum_{j=1}^{ L_m}(X^1X^2 \pm Y^1Y^2)_j
    \end{aligned}
\end{align}

Indeed, it is straightforward to see that the twist condensates result in an identical scattering process.
For illustration, Figure \ref{fig:2flavour_allcondensates} (b) shows the vector charge densities for the Andreev wall through the twist condensate.

\paragraph{The Maldacena--Ludwig wall.}

After triality, we know that three of the four rotated fermions (spinors of the original Dirac electrons) normal scatter, while the last Andreev scatters \cite{Maldacena_1997}:
\begin{align*}
    \phi_L^\mathrm{ch} = \phi_R^\mathrm{ch}, \quad \phi_L^\mathrm{sp} = \phi_L^\mathrm{sp}, \quad \phi_L^\mathrm{fl} = \phi_L^\mathrm{fl}, \quad \phi_L^\mathrm{X} = -\phi_L^\mathrm{X}
\end{align*}
up to constants.
With this, we understand how to construct the ML wall: we simply need to condense these spinors in the original Dirac electron basis.
We thus obtain the ML wall by condensing $\cos (2\varphi^{\mathrm{ch}}), \cos (2\varphi^{\mathrm{sp}}), \cos (2\varphi^{\mathrm{fl}})$ and $\cos (2\theta^{\mathrm{X}})$, where
\begin{align}\label{eq:triality_transformation}
    \begin{pmatrix}
    \varphi^{\mathrm{ch}}\\\varphi^{\mathrm{sp}}\\\varphi^{\mathrm{fl}}\\\varphi^{\mathrm{X}}
    \end{pmatrix}
    = R
    \begin{pmatrix}
        \varphi^{1}\\\varphi^{2}\\\varphi^{3}\\\varphi^{4}
    \end{pmatrix}, \quad R = \frac12 \begin{pmatrix}
        + & + & + & + \\ + & - & + & - \\ + & + & - & - \\ + & - & - & + 
        \end{pmatrix},
\end{align}
and similarly for $\theta^a$. This change of basis implements $\mathsf{SO(8)}$ triality~\cite{TongTurner2020}.
The relevant perturbation to condense to get the Maldacena--Ludwig wall is
\begin{align}
    &H_\text{ML} = -\frac{\lambda_\varphi}{4}\sum_{j=1}^{\lfloor L_m/2 \rfloor}\left(\prod_{a=1}^4 \prod_{k=1}^{2j-1}Z_k^a \right) \\
    &\times \left(3 - Z^{12} - Z^{13} + Z^{14} + Z^{23}
        - Z^{24} - Z^{34} + 3Z^{1234} \right)_{2j}\nonumber \\
        &-\frac{\lambda_\theta}{16} \sum_{j=1}^{L_m} \left(S^{1,+} S^{2,-} S^{3,-} S^{4,+} + \text{h.c.} \right)_j, \nonumber
\end{align}
where $Z^{12} \equiv Z^1Z^2$ and so on.
We rotate to the triality basis to find the condensate, but incoming scattering particle remains a physical Dirac flavour.
By writing the Dirac flavour in the triality basis, i.e. converting it to a composite particle of four twist fields \cite{Maldacena_1997}, we know after scattering that the sign of $\phi^\mathrm{X}$ flips, after which we rotate back to the original basis to read off the predicted vector charges.
$Q_\mathrm{in}$ is now a four-component vector, in the case of a flavour-1 probe simply $(1,0,0,0)$.
In the rotated basis this is $Q' = RQ$, such that the outgoing particle's predicted vector charge is determined schematically as
\begin{align}\label{eq:scattering_transformation}
    Q_\mathrm{in} \stackrel{\textrm{triality}}{\longrightarrow} Q_\mathrm{in}' \stackrel{\textrm{scatter}}{\longrightarrow} Q_\mathrm{out}' \stackrel{\textrm{triality}}{\longrightarrow} Q_\mathrm{out}.
\end{align}
For the flavour-1 probe, we expect $Q_\mathrm{out} = \tfrac12(1,1,1,-1)$.

\begin{figure}[t]
    \centering
    \includegraphics[width=\linewidth]{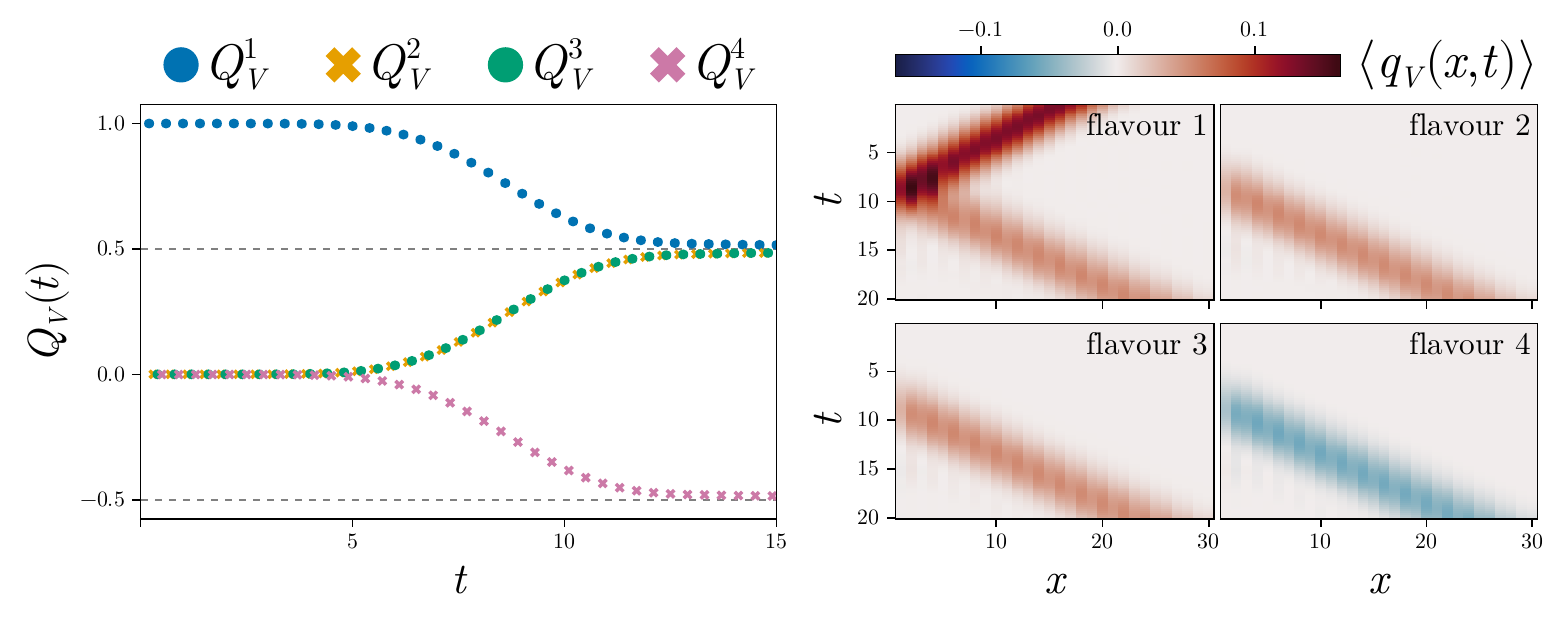}
    \caption{ Scattering of a flavour-1 electron wavepacket off the Maldacena--Ludwig wall.
    The left panel shows the \textit{total} $\mathsf{U(1)_V}$ charge $Q_V^a$ as the wavepacket time evolves.
    The charges are plotted alternately for clarity.
    To the right, a heatmap of the vector charge densities is plotted.
    We see that the outgoing vector charges are $Q_\mathrm{out} = \tfrac12(1,1,1,-1)$ which is in agreement with the theoretical prediction.}
    \label{fig:ML_scattering_flavour1}
\end{figure}

Figure \ref{fig:ML_scattering_flavour1} shows this scattering process precisely for $Q_\mathrm{in} = (1,0,0,0)$.
To the left, we plot the total vector charge of the wavepackets for all four flavours as they time evolve.
Indeed, the condensate realises a Maldacena--Ludwig wall; the outgoing charges are fractional, with $Q_\mathrm{out}$ as written above.
The right panel shows the same scattering process, but now the vector charge densities are plotted.
The other flavours scattering off the wall are given in the supplemental material~\cite{NumasawaTsujiWatanabe2026,TachikawaTsujiWatanabe2026}.

The Maldacena--Ludwig wall is a special case of our original picture, Figure \ref{fig:OLORscattering}.
We interpret the composite particle of twist fields as a rotated fermion with $\Delta = 4 \times \tfrac{1}{8}$, so we can view the ML wall as condensing four decoupled rotated fermion bilinears.
This is unique to $\mathsf{SO}(2N_f)$ for $N_f = 4$, where the composite twist fields have the same dimension as the fermion. 

\paragraph{Conclusion and Outlook.}
In this Letter, we have realised the Maldacena–Ludwig monopole boundary condition on the lattice by condensing non-local twist fields along a segment of a critical free-fermion system.
These fields lie outside the local operator algebra of the original fermionic theory.
This mismatch has a direct signature in scattering: an incoming fermion reflects from the wall as an excitation carrying fractional flavour charges.
Our numerical simulations confirm the predicted outgoing charges and support the interpretation of the reflected excitation as a fermion in a twisted sector~\cite{vanBeestEtAl2025,CordovaEtAl2026}.
The gapped segment that forms the wall admits an interpretation in terms of symmetric mass generation (SMG)~\cite{EichtenPreskill1986,Wen2013,YouEtAl2018,WangYou2022,Tong2022,MoulandTongZan2026,HasenfratzXu2026,FidkowskiKitaev2010}.
It preserves $\mathsf{SU(4)_V} \times \mathsf{U(1)_A}$ without forming a fermion bilinear condensate.
In Wang and Wen’s construction for the 3450 model~\cite{Wang_smg1,Wang_smg2}, the multi-fermion interactions responsible for gapping are irrelevant at the free-fermion fixed point.
Opening a gap therefore requires sufficiently strong interactions or additional current-current interactions that render the gapping operators relevant~\cite{zakharov_smg}.
In our construction, the twist fields are already relevant at the free-fermion fixed point, so even a weak twist-field perturbation can open a gap.
A natural next step is to construct lattice twist fields beyond those obtained by the $\mathbb{Z}_2$ gauging used here.
Such an extension would open the way to a lattice realisation of monopole scattering for $N_f=3$ and beyond.

\acknowledgments
B.D. was supported by BOF-GOA (Grant No.\ BOF23/GOA/021).
A.U. was supported by the FWO Junior Postdoctoral Fellowship (grant No.\ 12AHS26N). 
T.N. was supported by MEXT KAKENHI Grant No.~23K13094 and 24H00944 and by JST PRESTO Grant No.~JPMJPR2359.
M.W. was supported by Grant-in-Aid for Early-Career Scientists No.~25K17387, and by a MEXT KAKENHI Grant No.~24H00957.
All simulations were done with the open-source packages TensorKit.jl \cite{tensorkit} and MPSKit.jl \cite{mpskit}.

\bibliography{bibliography}

\clearpage
\onecolumngrid
\begin{center}
\textbf{Supplemental Material}
\end{center}
\vspace{0.2cm}
\twocolumngrid

\begin{table*}[tp]
\caption{Bosonisation dictionary for the vertical ordering, Eq. \ref{eq:vrep_spinoperators}, in both Fermi momentum conventions.
The continuum forms of the fermion bilinears hold up to constants.
The $\varphi$ twists sit on sites $(2j-1, 2j)$, while the $\theta$ twists and electrons sit on site $j$.
$V_\theta^\pm$ drops a constant $\mp i$, which is a shift in the origin of $\theta$.
The $\mathsf{U(1)}$ vector and axial charges $(Q_V, Q_A)$ are noted as well.
Multi-flavour electron bilinears are also given, labeled by flavours $a,b$.
$\mathcal{P}_j^{ab} = \prod_{k<j}Z_k^aZ_k^b$ represents the merged JW strings.
With $e_a$ the unit charge vector of flavour $a$: $\dagger (Q_V, Q_A) = (\pm(e_a-e_b),\pm(e_a+e_b))$ and $\ddagger (Q_V, Q_A) = (\pm(e_a+e_b),\pm(e_a-e_b))$.
}
    \begin{ruledtabular}
        \begin{tabular}{lcll}
            continuum & $(Q_V,Q_A)$ & $k_F = 0,\pi$ &  $k_F = \pm\frac\pi2$ (main text) \\[3pt]
            \colrule\\[-7pt]
            $\psi^\dagger_{R/L} = e^{i\theta}e^{\mp i\varphi}$ & $(+1,\pm1)$ & $c^\dagger_j \simeq \psi_R^\dagger + (-1)^j\psi_L^\dagger$ & $c^\dagger_j \simeq (-i)^j\psi_R^\dagger + i^j\psi_L^\dagger$ \\[3pt]
            Lattice electron & & $c^\dagger_j = \tfrac12\vmu_{j-\frac12}S^+_j$ & same \\[3pt]
            \colrule\\[-7pt]
            $\psi_R^\dagger\psi_L + \text{h.c.}$ & $(0,\pm2)$ & $(-1)^jc^\dagger_jc_j \stackrel{\text{JW}}{=} \tfrac12(-1)^j(1+Z_j)$ & same \\[3pt]
            $\psi_R^\dagger\psi_L^\dagger + \text{h.c.}$ & $(\pm2,0)$ & $-i(-1)^jc^\dagger_jc^\dagger_{j+1} + \text{h.c.}$ & $c^\dagger_jc^\dagger_{j+1} + \text{h.c.}$ \\[3pt]
            & & $\stackrel{\text{JW}}{=} -\tfrac12(-1)^j(X_jY_{j+1} + Y_jX_{j+1})$ & $\stackrel{\text{JW}}{=} -\tfrac12(X_jX_{j+1} - Y_jY_{j+1})$ \\[3pt]
            \colrule\\[-7pt]
            $e^{\pm i\theta}$ & $(\pm1,0)$ & $(\pm i)^{j-1}S^\pm_j$ & $(-1)^jS^\pm_j$ \\[3pt]
            $e^{\mp i\varphi}$ & $(0,\pm1)$ & $(-1)^j\prod_{k\le2j-1}Z_k\,(1 \mp iZ_{2j})$ & same \\[3pt]
            \colrule\\[-7pt]
            $\psi_R^{a\dagger}\psi_L^b + \psi_R^{b\dagger}\psi_L^a + \text{h.c.}$ & $\dagger$ & $(-1)^j\left(c^\dagger_{j,a}c_{j,b} + \text{h.c.}\right)$ & same \\[3pt]
            $\quad\sim e^{\pm i(\varphi^a+\varphi^b)}e^{\pm i(\theta^a-\theta^b)}$ & & $\stackrel{\text{JW}}{=} \tfrac14(-1)^j\mathcal{P}_j^{ab}\kappa_a\kappa_bS_j^{a,+}S_j^{b,-} + \text{h.c.}$ & \\[3pt]
            $\psi_R^{a\dagger}\psi_L^{b\dagger} - \psi_R^{b\dagger}\psi_L^{a\dagger} + \text{h.c.}$ & $\ddagger$ & $(-1)^jc^\dagger_{j,a}c^\dagger_{j,b} + \text{h.c.}$ & $c^\dagger_{j,a}c^\dagger_{j,b} + \text{h.c.}$ \\[3pt]
            $\quad\sim e^{\pm i(\theta^a+\theta^b)}e^{\pm i(\varphi^a-\varphi^b)}$ & & $\stackrel{\text{JW}}{=} \tfrac14(-1)^j\mathcal{P}_j^{ab}\kappa_a\kappa_bS_j^{a,+}S_j^{b,+} + \text{h.c.}$ & $\stackrel{\text{JW}}{=} \tfrac14\mathcal{P}_j^{ab}\kappa_a\kappa_bS_j^{a,+}S_j^{b,+} + \text{h.c.}$ \\[3pt]
            $i\left(\psi_R^{a\dagger}\psi_L^{b\dagger} + \psi_R^{b\dagger}\psi_L^{a\dagger}\right) + \text{h.c.}$ & $\ddagger$ & $-i(-1)^jc^\dagger_{j,a}c^\dagger_{j+1,b} + \text{h.c.}$ & $c^\dagger_{j,a}c^\dagger_{j+1,b} + \text{h.c.}$ \\[3pt]
            $\quad\sim e^{\pm i(\theta^a+\theta^b)}e^{\pm i(\varphi^a-\varphi^b)}$ & & $\stackrel{\text{JW}}{=} -\tfrac i4(-1)^j\mathcal{P}_j^{ab}Z_j^b\kappa_a\kappa_bS_j^{a,+}S_{j+1}^{b,+} + \text{h.c.}$ & $\stackrel{\text{JW}}{=} \tfrac14\mathcal{P}_j^{ab}Z_j^b\kappa_a\kappa_bS_j^{a,+}S_{j+1}^{b,+} + \text{h.c.}$ \\[3pt]
        \end{tabular}
    \end{ruledtabular}
    \label{tab:bosonisation_dictionary}
\end{table*}

\section{Lattice representations of twist fields}

In this appendix, we start with the convention where the Fermi momenta lie at 0 and $\pi$.
Compared to the main text's fermion frame $c_j$, this one is related by a simple rotation: $c_j' = (-i)^jc_j$, and similarly for the rotated spins $S_j'^{\pm } = (\pm i)^jS_j^\pm$.
We drop the primes from here on, and translate back to the main text's convention at the end.
Only with this frame and momentum convention do the Majorana species decouple to ferromagnetic Ising chains.
The bulk XX chain becomes
\begin{align*}
    H_0 = -it\sum_j\left(c^\dagger_jc_{j+1} - \text{h.c.}\right) = \frac t2\sum_j\left(X_jY_{j+1} - Y_jX_{j+1}\right)
\end{align*}
with $\varepsilon_k = 2t\sin k$.
The final results are summarised in Table \ref{tab:bosonisation_dictionary}.

\subsection{Jordan--Wigner transformation conventions}

For simplicity we consider 1 Dirac flavour.
The Jordan--Wigner transformation tells us that, given any single-ordered Majorana chain $\eta_1, \eta_2, \dots \eta_{2L}$, we can pair $(\eta_{2m-1},\eta_{2m})$ into qubit $m$ and set $Z_m = i\eta_{2m-1}\eta_{2m}$.
We fix the conventions by defining $\eta_{2m-1} = \mu_{m-\frac12}X_m$ and $\eta_{2m} = -\mu_{m-\frac12}Y_m$, with $\sigma_m = X_m$ and $\mu_{m+\frac12} = \prod_{k\leq m}Z_k$.
With a Dirac fermion $c_m = \tfrac12(\eta_{2m-1} +i\eta_{2m})$ we get $c_m^\dagger = \tfrac12 \mu_{m-\frac12}S_m^+$ and $n_m = \tfrac12(1+Z)_m$ with $S^\pm = X\pm iY$.

We define a partial Majorana string $P_\ell = \eta_1\eta_2\cdots\eta_\ell$ and find 
\begin{align}\label{eq:jw_lemma}
    \begin{aligned}
    P_{2m} &= \prod_{k=1}^m(-iZ_k) = (-i)^m \mu_{m+\frac12},\\
    P_{2m-1} &= P_{2m-2}\,\eta_{2m-1} = (-i)^{m-1}\sigma_m.
    \end{aligned}
\end{align}
Notably, even-length strings are identified with disorder operators, and odd-length ones with order operators.
In the main text, we chose an ordering $\mathbf{\eta} = (\chi_1^1, \chi_1^2, \chi_2^1, \chi_2^2, \dots, \chi_L^1, \chi_L^2)$; we refer to this as the \textit{vertical} ordering.
Here, we have $L$ qubits per Dirac flavour, and the Dirac chain transforms to the rotated XX chain above.
We label its (dis)order operators by 
\begin{align}\label{eq:vrep_spinoperators}
    \vsig_j = X_j, \quad \vmu_{j-\frac12} = \prod_{k<j}Z_k,
\end{align}
with scaling dimensions $\tfrac14$.
Below, it is beneficial to consider another ordering, namely that where the Majoranas are grouped per species, $\eta = (\chi_1^1, \chi_2^1,\dots , \chi_L^1, \chi_1^2, \chi_2^2, \dots, \chi_L^2)$.
We call this the \textit{horizontal} ordering, and each species has $L/2$ qubits spanned by $(\chi^\alpha_{2m-1}, \chi^\alpha_{2m})$.
We get two decoupled ferromagnetic Ising chains per Dirac flavour; the (dis)order operators are now the Ising ones,
\begin{align}
    \sigma^\alpha_m = X^\alpha_m, \quad \mu^\alpha_{m-\frac12} = \prod_{k < m}Z^\alpha_k,
\end{align}
with scaling dimensions $\tfrac18$.
The horizontal ordering makes the Ising copies explicit, where we know the continuum forms of the twist fields.
Therefore, in what follows a twist field is written as a Majorana string, which we identify with Ising operators in the horizontal ordering, but read off in the vertical ordering.

Though ultimately unimportant to the end result, as will be clear, we wish to treat the Klein factors carefully.
These appear to restore the anticommutation relations of different species of Majorana strings, while the spin operators act on different qubits and commute.
Per-species Majorana strings $P^\alpha_\ell = \chi^\alpha_1\chi^\alpha_2\cdots\chi^\alpha_\ell$ will be of use.
Species-2 strings start after all of species 1, so $P^2_\ell = P_L^{-1} P_{L+\ell}$ with $P_L = (-i)^{L/2}K$ with $K = \prod_k Z_k^1$ the parity of species 1.
For even-length strings the factors $K$ cancel, $P_{2m}^2 = (-i)^m \mu_{m+\frac12}^2$, while for odd-length ones a factor remains, $P_{2m-1}^2 = (-i)^{m-1} K \sigma_m^2$.
This Klein factor matters when taking products of order operators, where we then absorb it into the species-1 factor,
\begin{align*}
    \sigma^1_m K\sigma^2_m = i\,\hat{\sigma}^1_m\sigma^2_m, \quad \hat{\sigma}^1_m = -i\sigma^1_m K.
\end{align*}
We essentially define an order operator whose Majorana string runs to the other end of species 1, $\hat\sigma^1_m \propto \chi^1_{2m}\chi^1_{2m+1}\cdots\chi^1_L$, which originates from a JW transformation which starts from the right end.
This makes $\hat{\sigma}^1 \sigma^2$ Hermitian.
This does not change anything for disorder operators: we simply get a relabeling without a phase,
\begin{align*}
    \mu^1_{m+\frac12}K\sigma^2_{m'} = \hat\mu^1_{m+\frac12}\sigma^2_{m'}, \quad \hat\mu^1_{m+\frac12} = \mu^1_{m+\frac12}K = \prod_{k>m}Z^1_k.
\end{align*}
We drop the hat notation below, which would only appear where $K$ has been absorbed.

\subsection{Bosonisation conventions}

As alluded to in the main text, we make use of bosonisation to represent the twist fields on the lattice in the spin representation.
Bosonising the fermion fields as $\psi_{R/L}^a \sim \kappa e^{i\phi_{R/L}^a}$ with $\kappa$ the Klein factor leads to compact bosonic fields
\begin{align}\label{eq:bosonisation_convention}
    \varphi^a = \frac{1}{2}\left(\phi_R^a - \phi_L^a \right), \quad \theta^a = -\frac{1}{2}\left( \phi_R^a + \phi_L^a \right).
\end{align}
Here as well, we only denote the flavour index where it is important to do so.
In terms of left and right densities, the total vector and axial charge are
\begin{align}\label{eq:QVQA_from_nRnL}
    Q_V = n_R + n_L, \quad Q_A = n_R - n_L.
\end{align}
By definition, $\psi_R$ lowers $n_R$ by 1, so we correctly read off $(Q_V, Q_A) = (-1, -1)$.
By decomposing the chiral fermions into their twist components,
\begin{align}\label{eq:fermion_twist_decomposition}
    \psi_R^\dagger = e^{i\theta}e^{-i\varphi}, \quad \psi_L^\dagger = e^{i\theta}e^{+i\varphi},
\end{align}
we immediately find the $\mathsf{U(1)_V}$-invariance of the $\varphi$ twist, and the $\mathsf{U(1)_A}$-invariance of the $\theta$ twist: $Q_A(e^{i\varphi}) = -1, Q_V(e^{i\theta}) = +1$.

We are tasked with writing down these continuum twist fields on the lattice.
The difficulty in this lies in figuring out on which lattice sites these operators act.
The operator product expansion (OPE) will tell us how the fields behave when approaching one another in the continuum, but on the lattice this is often not enough to be sensitive to offsets of the order of the lattice spacing $a$, which essentially tells us which descendants get mixed ($\partial \sim 1/a$).
On top of that, this does not reveal the (non-)local nature of the operator on the lattice.
What helps us settle this are symmetry charges and string structure.

\subsection{Lattice representation of \texorpdfstring{$e^{\pm i \varphi}$}{exp ivarphi }}

We already know in the continuum that $e^{\mp i\varphi}$ must be proportional to $\sigma^1\sigma^2 \mp i \mu^1 \mu^2$,
where the superscripts now refer to the two Ising variables which build up the bosonised Dirac fermion theory \cite{yellowbook}.
The relative sign is fixed by our convention above, namely the one that gives $e^{\mp i\varphi}$ the axial charge $Q_A = \pm 1$.
The real part $\cos \varphi \sim \sigma^1 \sigma^2$ on the lattice is found easily by considering its OPE.
Assume that the two Ising species sit on the same site.
Then,
\begin{align*}
    \lim_{x \rightarrow y}\frac{\cos \varphi(x)\cos \varphi(y)}{(x-y)^{\frac{1}{2}}} &\stackrel{\text{lat}}{\rightarrow} (\sigma^1_j \sigma^2_j)(\sigma^1_{j+1} \sigma^2_{j+1})\\
    &= (\sigma^1_j \sigma^1_{j+1})(\sigma^2_j \sigma^2_{j+1}) \\
    &= 1 + (\varepsilon^1 + \varepsilon^2)_j + (\varepsilon^1\varepsilon^2)_j,
\end{align*}
with $\varepsilon^1 + \varepsilon^2 = \psi_R^\dagger \psi_L + \text{h.c.}$.
Since the OPE of $e^{\pm i\varphi}$ with itself does not contain the identity channel, and the marginal term $\varepsilon^1\varepsilon^2$, just like the identity, comes from $e^{i\varphi}\times e^{-i\varphi}$, what remains is precisely the (staggered) mass $\cos 2\varphi$.

The $\sin \varphi$ lattice form is slightly more involved and is best derived by going over to the horizontal JW ordering introduced above.
We make use of the Majorana strings $P_j^\alpha$ to rewrite $\vmu_{j-\tfrac12}$.
By anticommuting the Majoranas to group them per species, we find
\begin{align*}
    \vmu_{j-\tfrac12} = i^{j-1}(-1)^{\tfrac12(j-1)(j-2)}P_{j-1}^1P_{j-1}^2,
\end{align*}
where importantly the Majorana strings are equal in length. Filling in Eq. \ref{eq:jw_lemma}, we find
\begin{align*}
    \vmu_{j-\tfrac12} = \begin{cases}
        (-1)^m\mu^1_{m+\frac12}\mu_{m+\frac12}^2, & j - 1 = 2m ~(j\text{ odd}),\\
        (-1)^m\sigma^1_{m}\sigma_{m}^2, & j - 1 = 2m - 1 ~(j\text{ even}).
    \end{cases}
\end{align*}
Without absorbing the Klein factor, the $j$ even expression is $(-1)^m (-i) \sigma^1 K \sigma^2$.
From this, we read off once again that the order operators lie on the same site, but this is also the case for the disorder operators.
Combined with Eq. \ref{eq:vrep_spinoperators} and $\vmu_{2m+\frac12} = \vmu_{2m-\frac12}Z_{2m}$, we rewrite as
\begin{align*}
    \sigma^1_m\sigma^2_m = (-1)^m\vmu_{2m-\frac12}, \quad \mu^1_{m+\frac12}\mu^2_{m+\frac12} = (-1)^m\vmu_{2m-\frac12}Z_{2m},
\end{align*}
so $\sigma^1 \sigma^2 \mp i \mu^1\mu^2$ becomes
\begin{align}
    (e^{\mp i \varphi^a})_j &\equiv V_{\varphi^a, j}^{(\pm)} = (-1)^j\left(\prod_{k=1}^{2j-1}Z_k^a \right)(1 \mp iZ^a)_{2j},
\end{align}
where we relabel the vertical sites $(2m-1, 2m)$ as $j$ in the main text.
The other option was to split the disorder operators symmetrically around site $j$.
However, this can be rejected immediately: $\mu^1_{j-\frac12}\mu^2_{j+\frac12} = \mu^1_{j-\frac12}\mu^2_{j-\frac12} Z_j^2 \sim \mu^1 \mu^2\varepsilon^2$ only carries $\varepsilon^2$, breaking the $1\leftrightarrow 2$ symmetry of the decoupled Ising systems.
This operator contains only $Z$s, so it has the same expression in the main text's convention.

\subsection{Lattice representation of \texorpdfstring{$e^{\pm i \theta}$}{exp itheta }}

We start again in the vertical ordering.
In this case, the continuum form is $\sigma^1\mu^2 \mp i \mu^1\sigma^2$.
We know from the previous discussion that the Majorana string's total length must be odd.
There are however two options to an odd-length string ending on some site $j$:
\begin{align*}
    G_j &= \chi_1^1\chi_1^2 \hdots \chi^1_{j-1}\chi^2_{j-1}\chi_j^1 = P_{2j-1}, \\
    H_j &= \chi_1^1\chi_1^2 \hdots \chi^1_{j-1}\chi^2_{j-1}\chi_j^2 = P_{2j-2} \chi_j^2
\end{align*}
Although we define these immediately with Majoranas in the vertical ordering, these are representation-independent.
Indeed, we now represent them in the equivalent horizontal ordering and rearrange the Majoranas to find
\begin{align*}
    G_j = (-1)^{\tfrac12j(j-1)}P_j^1P^2_{j-1}, \quad H_j = (-1)^{\tfrac12(j-1)(j-2)}P_{j-1}^1P_j^2.
\end{align*}
Inserting Eq. \ref{eq:jw_lemma} then gives us
\begin{align*}
    G_{2m+1} &= \sigma^1_{m+1}\mu^2_{m+\frac12},\\  H_{2m+1} &= \mu_{m+\frac12}^1\sigma^2_{m+1}, ~j \text{ odd,}\\
    G_{2m} &= i\mu^1_{m+\frac12}\sigma_m^2, \\
    H_{2m} &= -i\sigma^1_m \mu^2_{m+\frac12},~j \text{ even}.
\end{align*}
With this, we identify
\begin{align*}
    j = 2m+1:&\quad \sigma^1_{m+1}\mu^2_{m+\frac12} \mp i\,\mu^1_{m+\frac12}\sigma^2_{m+1} = G_j \mp iH_j, \\
    j = 2m:&\quad \sigma^1_m\mu^2_{m+\frac12} \mp i\,\mu^1_{m+\frac12}\sigma^2_m = \mp\left(G_j \mp iH_j\right).
\end{align*}
Again, with the ferromagnetic Ising operators we have no site-dependent prefactor on the left-hand side, so we read off
\begin{align}
    (e^{\pm i\theta^a})_j \equiv V^{(\pm)}_{\theta^a,j} = (\mp1)^{j-1}\left(G_j \mp iH_j\right).
\end{align}
In the vertical representation, we get
\begin{align*}
    G_j = (-i)^{j-1}\vsig_j = (-i)^{j-1}X_j, \quad  
    H_j = -(-i)^{j-1}Y_j,
\end{align*}
so ultimately
\begin{align*}
    V^{(\pm)}_{\theta,j} = (\pm i)^{j-1}S^\pm_j.
\end{align*}
In the main text's convention of $k_F = \pm \tfrac{\pi}{2}$, we rotate the spin operator $S_j^\pm$ to $(\pm i)^j S_j^\pm$, so
\begin{align}
    (e^{\pm i\theta^a})_j \equiv V^{(\pm)}_{\theta^a, j} = \mp i\,(-1)^j S^{a,\pm}_j \simeq (-1)^j S^{a,\pm}_j,
\end{align}
where we drop a constant $\mp i$, as it is simply a global rotation which only shifts the origin of $\theta$, and could have been absorbed in the definition of the rotated Dirac fermion.
With this, we also get $\left(e^{ i\theta^a}\right)^\dagger = e^{- i\theta^a}$.

Returning to the Klein factors, we had absorbed them simply to let intermediate formulas be written as products of commuting Ising species.
For $V_\varphi$, not absorbing this would change the form of $\cos \varphi$ to $-i\sigma^1 K \sigma^2$, but the end result is built from $\vmu$ and $Z$ which do not contain $K$.
Meanwhile, $K$ only appears next to a disorder operator in $V_\theta$ where it does not contribute a factor $i$, and it enters the odd- and even-$j$ forms in the same term, so the sign $(\mp1)^{j-1}$ is unaffected.

\section{Multi-flavour pinning through condensation}

In the main text, we worked out how the pinning of any harmonic $m \varphi$ or $m\theta$ with $m \in \mathbb{Z}$ is sufficient to get normal or Andreev scattering, respectively.
This was done for one Dirac flavour, $N_f = 1$.
Here, we illustrate the generic multi-flavour case.
This approach is strongly motivated by how the unitarity puzzle concerning the ML wall was resolved in the first place, namely finding an appropriate basis where the scattering processes are linear within their flavours \cite{Maldacena_1997}.
In other words, given a scattering process, we look for the rotation where in the new basis, the $N_f$ coupled flavours decouple to $N_f$ single-flavour processes.

Given particles $\phi_L = (\phi_L^1, \dots, \phi_L^{N_f})$, and likewise for $\phi_R, \varphi$ and $\theta$, an incoming operator is written generically as
\begin{align*}
    O_L = e^{-iQ_\mathrm{in} \cdot \phi_L} = \prod_{a=1}^{N_f}e^{-iQ_{\mathrm{in},a}\phi_L^a},
\end{align*}
with now a charge vector $Q_\mathrm{in}$.
For example, a flavour-$a$ electron has $Q_\mathrm{in} = e_a$, the $a$-th unit vector.
The scattering process is now set by some matrix $M$ which maps charge vectors: 
\begin{align*}
    e^{-iQ_\mathrm{in} \cdot \phi_L} \rightarrow e^{-iMQ_\mathrm{in} \cdot \phi_R},
\end{align*}
or thus $Q_\mathrm{out} = MQ_\mathrm{in}$. For the boundary-state formulation of chiral current gluing, see Ref.~`\cite{SmithTong2020}
Schematically, we understand the scattering process to decompose into the steps mapped out in the main text.
In other words, $M = RDR^T$ where $R$ is an orthonormal basis of eigenvectors of $M$, or thus the basis where the multi-flavour wall decomposes into $N_f$ independent single-flavour walls.
We work with walls which pin one field per (rotated) flavour, such that $M$ is symmetric and orthogonal with $M^2 = 1$.
$R$ is orthogonal with rows $R_{a'}$ where primed indices refer to the rotated basis, so transformations
\begin{align*}
    \varphi^{a'} = R_{a'} \cdot \varphi = \sum_{a}R_{a'a}\varphi^a, \quad \theta^{a'} = R_{a'} \cdot \theta
\end{align*}
produce conjugate pairs again like in the single-flavour case.
Fields of different flavours commute, and the chiral fields rotate the same way, $\phi_{R, L}^{a'} = R_{a'} \cdot \phi_{R,L}$.
The matrix $D$ holds the eigenvalues and tells us which rotated fields to condense: $D_{a'} = 1$ means $\varphi^{a'}$ is pinned, while $D_{a'} = -1$ means $\theta^{a'}$ is pinned.
Each rotated flavour is decoupled, and follows the same scattering pattern as the single-flavour case, 
\begin{align*}
    \phi^{a'}_R = D_{a'} \phi^{a'}_L + \alpha^{a'}
\end{align*}
with $\alpha^{a'}$ the pinned value of the rotated field.
In the original basis,
\begin{align*}
    \phi_R(0) = M\phi_L(0) + R^T \alpha \,.
\end{align*}
Here, the pinned values also simply multiply the outgoing operator by a phase, so the measured vector and axial charges only depend on which field is pinned.
The values of the charges themselves are fixed by $M$.

With this, we find the appropriate condensate for a desired scattering process by proposing $M$ such that $Q_\mathrm{out} = MQ_\mathrm{in}$, which satisfies the conditions mentioned above.
By diagonalising $M$ we find eigenvalues $\pm 1$ forming $D$ and an orthonormal set of eigenvectors forming the rows of $R$.
For each $+1$ eigenvector we condense $\cos (n_{a'}R_{a'} \cdot \varphi)$, and for $-1$ $\cos (n_{a'}R_{a'} \cdot \theta)$ with $n_{a'} > 0$ such that $n_{a'}R_{a'}$ has integer entries.

We illustrate this for the normal two-flavour wall, i.e. the flavour-1 electron scattering to the flavour-2 one and vice-versa.
We then find as matrices
\begin{align*}
    M = \sigma^x \quad \rightarrow R = \frac{1}{\sqrt{2}}\begin{pmatrix}
        1 & 1 \\ 1 & -1
    \end{pmatrix}, \, D = \mathrm{diag}(1, -1),
\end{align*}
from which we read off that we need to pin $\varphi^{1'} = \varphi^1 + \varphi^2$ and $\theta^{2'} = \theta^1 - \theta^2$.
This is indeed what we do in the main text to realise this scattering behaviour.

\begin{figure}[t]
    \centering
    \includegraphics[width=\linewidth]{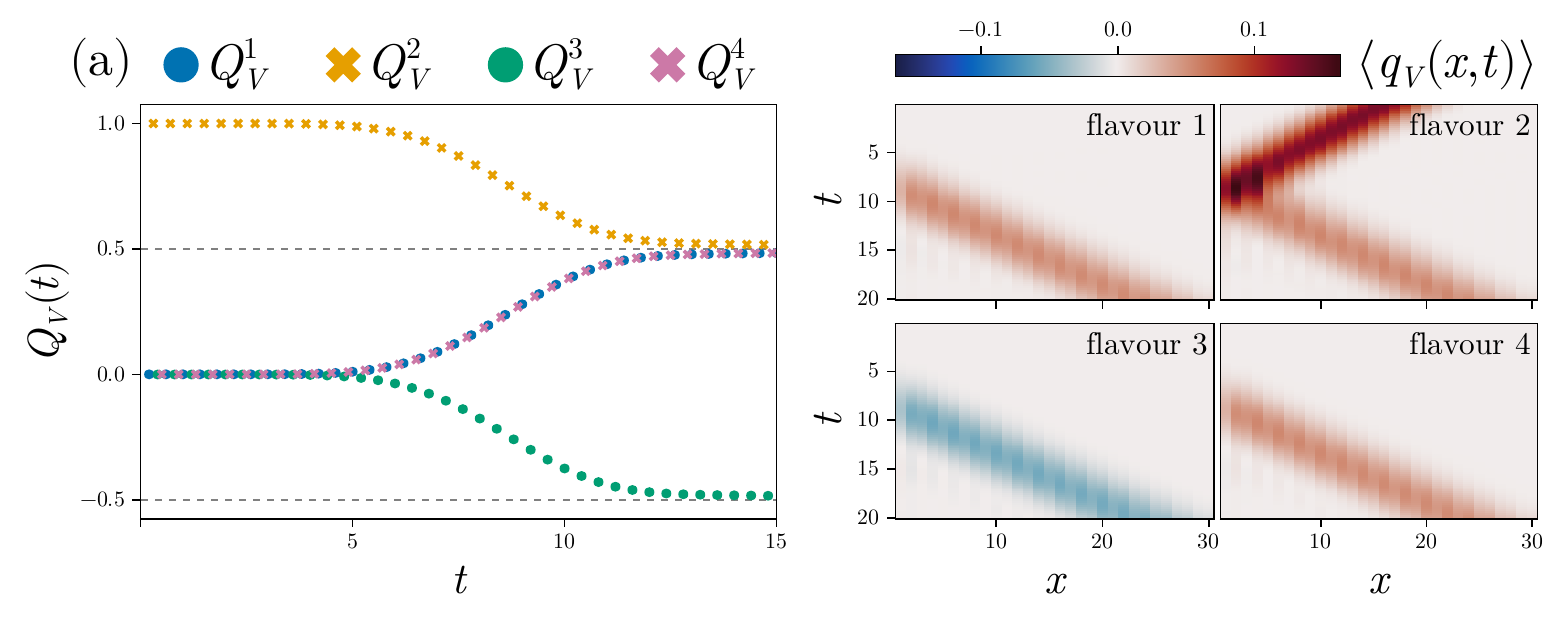}
    \includegraphics[width=\linewidth]{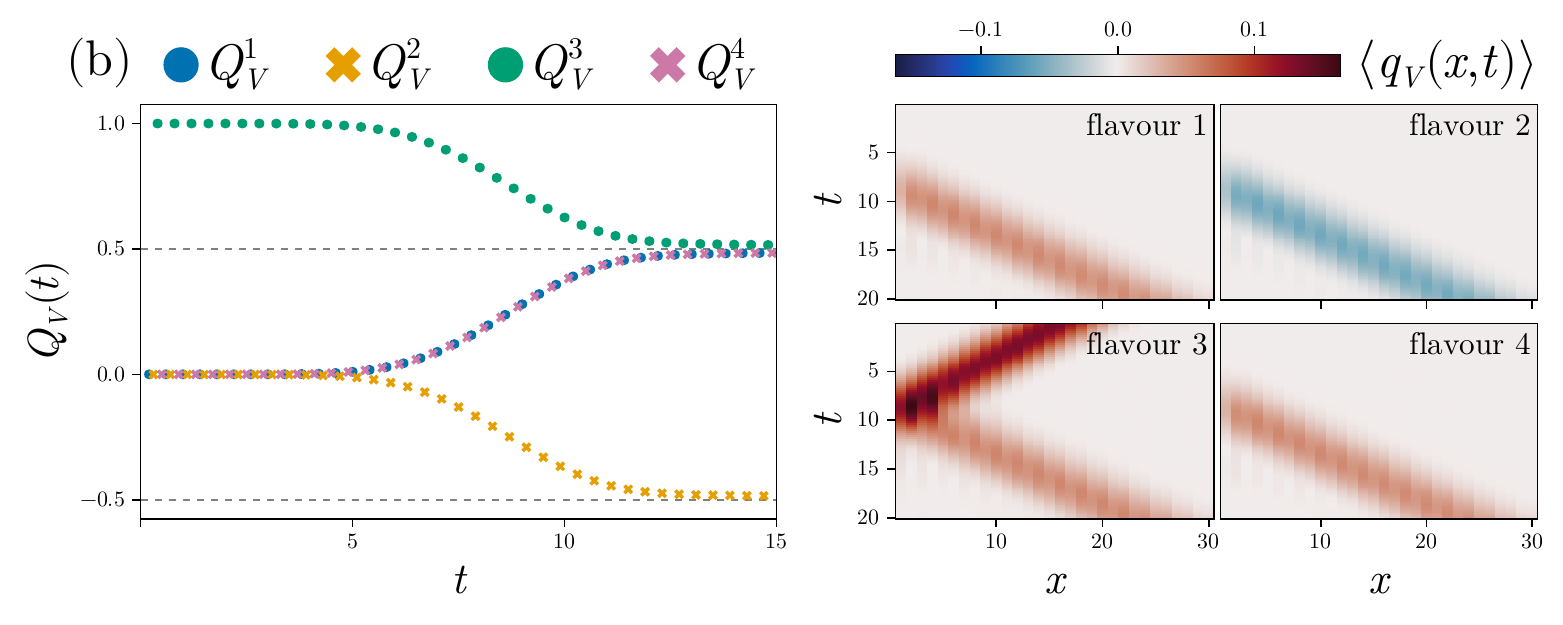}
    \includegraphics[width=\linewidth]{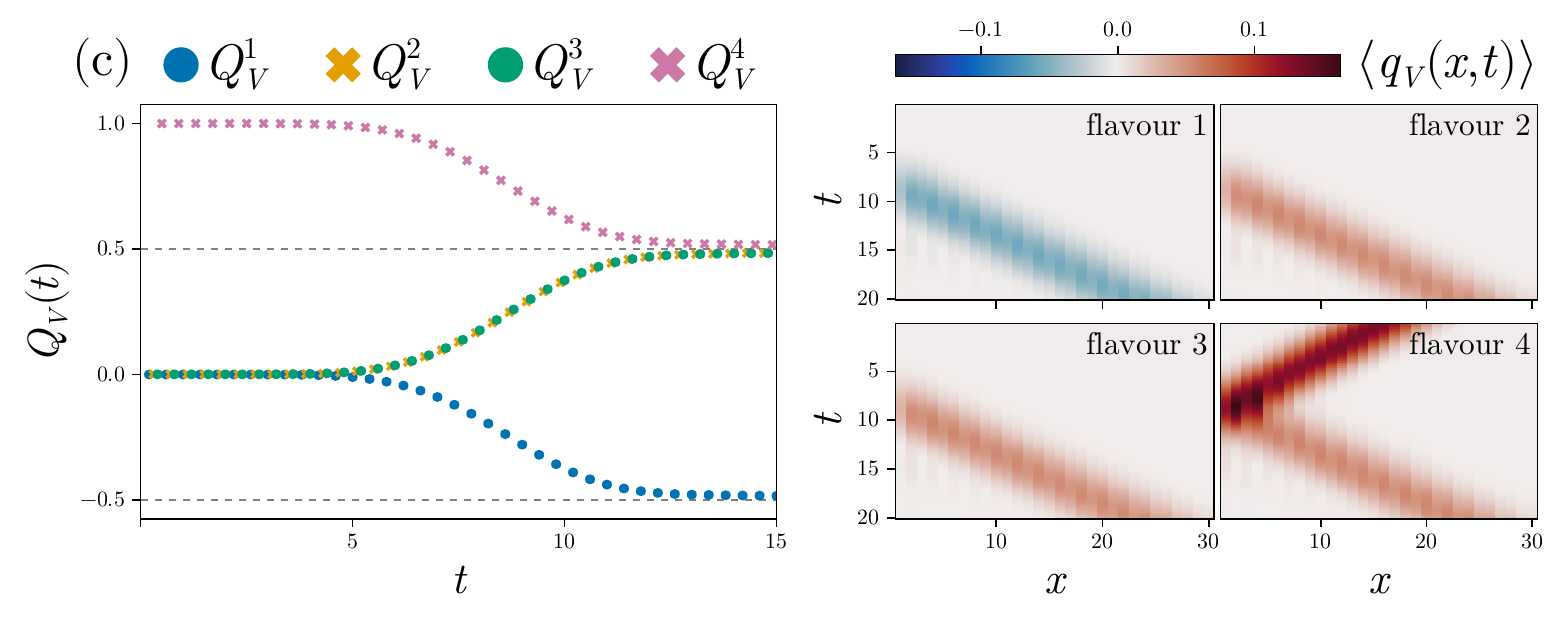}
    \caption{Scattering of the other single-flavour electron wavepackets off the Maldacena--Ludwig wall: (a) for an incoming flavour-2 one, (b) for flavour 3 and (c) for flavour 4.
    The main text showed this for the flavour-1 case.
    Similarly, the left panel shows the \textit{total} $\mathsf{U(1)_V}$ charge, and the right panel the densities of all flavours.
    The outgoing vector charges are in agreement with the rows of Table \ref{tab:MLscattering_theory}.}
    \label{fig:ML_scattering_flavours234}
\end{figure}

The main text already works this out for the ML case, where the triality action is captured by $R$ and the scattering action by $D$.
Thus, the charge mapping matrix $M$ corresponds to the rows of $Q_\mathrm{out}$ in Table \ref{tab:MLscattering_theory}.
The main text showed this scattering process for an incoming flavour-1 electron wavepacket.
Figure \ref{fig:ML_scattering_flavours234} shows this for the flavour-2, flavour-3 and flavour-4 case, all similarly agreeing with Table \ref{tab:MLscattering_theory}.

\begin{table}[b]
    \centering
    \begin{tabular}{c|c|c}
        Dirac flavour & $Q_\mathrm{in}$ & $Q_\mathrm{out}$\\
        \hline
        1 & $(+1,0,0,0)$ & $\tfrac12(+1,+1,+1,-1)$\\
        2 & $(0,+1,0,0)$ & $\tfrac12(+1,+1,-1,+1)$\\
        3 & $(0,0,+1,0)$ & $\tfrac12(+1,-1,+1,+1)$\\
        4 & $(0,0,0,+1)$ & $\tfrac12(-1,+1,+1,+1)$\\
    \end{tabular}
    \caption{Predicted $\mathsf{U(1)_V}$ charges of the 4 Dirac flavours after ML scattering, based on triality, see main text.}
    \label{tab:MLscattering_theory}
\end{table}

\section{MPS representation of multiple Dirac chains}

\begin{figure}[t]
    \centering
    \includegraphics[width=0.8\linewidth, page=1, valign=c]{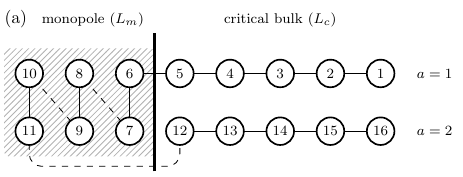}
    \hfill
    \includegraphics[width=0.8\linewidth, page=2, valign=c]{figures/latticegeometry.pdf}
    \caption{The folded MPS geometry we use to simulate $N_f $ Dirac chains with a relevant perturbation coupling these, specific to (a) $N_f = 2$ and (b) $N_f = 4$, with $L_m = 3, L_c = 5$ for illustration.
    Lines connect consecutive MPS sites, and do not reflect Hamiltonian couplings.
    }
    \label{fig:folded_geometry}
\end{figure}

Once multiple Dirac flavours are involved, the relevant perturbations to condense are of the form $\cos(\sum s_a\varphi^a)$ (or with $\theta^a$), where $s_a = \pm 1$.
Thus, we are required to simulate $N_f$ Dirac chains which are coupled in just the monopole region with the MPS ansatz which is most natural for a single chain.
To do this, we choose to snake the MPS in a way which is most appropriate depending on $N_f$.
The two geometries we use for $N_f = 2$ and $N_f = 4$ are shown in Figure \ref{fig:folded_geometry} (a) and (b), respectively.
We have found this geometry to strike a balance between maintaining the locality of the bulk (unperturbed) Hamiltonian, while the more problematic relevant perturbations are kept as local as possible.
Specifically for the $\theta$ twist terms, one can see that having every column be connected directly maximises its locality.
We are less worried about the $\varphi$ twist condensates, as they are fully diagonal so DMRG has an easy time optimising over these no matter how long-ranged they are.

We stress that there is nothing physical to the choices of geometry.
Notably, the spin representations we derived set the anchors of the Jordan--Wigner strings at the left end where the monopole region lies.
This still holds for these geometries, such that this string does not necessarily start at MPS site 1 nor be continuous.

\section{Wavepackets of twist fields}

\begin{table}[b]
    \centering
    \begin{tabular}{l|cc|c|c|c}
        field & $n_R^0$ & $n_L^0$ & $(Q_V^0, Q_A^0)$ & after $\mathsf{U(1)_V}$ & after $\mathsf{U(1)_A}$ \\ \hline
        $\psi_L^\dagger$ & 0 & 1 & $(+1, -1)$& $(+1, +1)$ & $(-1, -1)$ \\
        $e^{+i\theta}$ &  $+\tfrac12$ & $+\tfrac12$ & $(+1, 0)$ & $(+1, +1)$ & $(0, 0)$ \\
        $e^{-i\theta}$ & $-\tfrac12$ & $-\tfrac12$ & $(-1, 0)$ & $(-1, -1)$ & $(0, 0)$\\
        $e^{+i\varphi}$ & $-\tfrac12$ & $+\tfrac12$ & $(0, -1)$ & $(0, 0)$ & $(-1, -1)$ \\
        $e^{-i\varphi}$ & $+\tfrac12$ & $-\tfrac12$ & $(0, +1)$ & $(0, 0)$ & $(+1, +1)$ \\
    \end{tabular}
    \caption{Decomposition of fermion and twist fields into left- and right-moving components.
    $n_R^0$ and $n_L^0$ are the densities of the right-and left-moving components of the field, respectively, before scattering.
    From Eq. \ref{eq:QVQA_from_nRnL}, we read off the vector and axial charge of these fields before scattering.
    The last two columns give what $(Q_V, Q_A)$ should be when scattering the field off a $\mathsf{U(1)_V}$- (normal) or $\mathsf{U(1)_A}$-symmetric (Andreev) wall, assuming the right lump keeps on propagating rightwards.}
    \label{tab:twist_field_decomposition}
\end{table}

\begin{figure}[t]
    \centering
    \includegraphics[width=\linewidth]{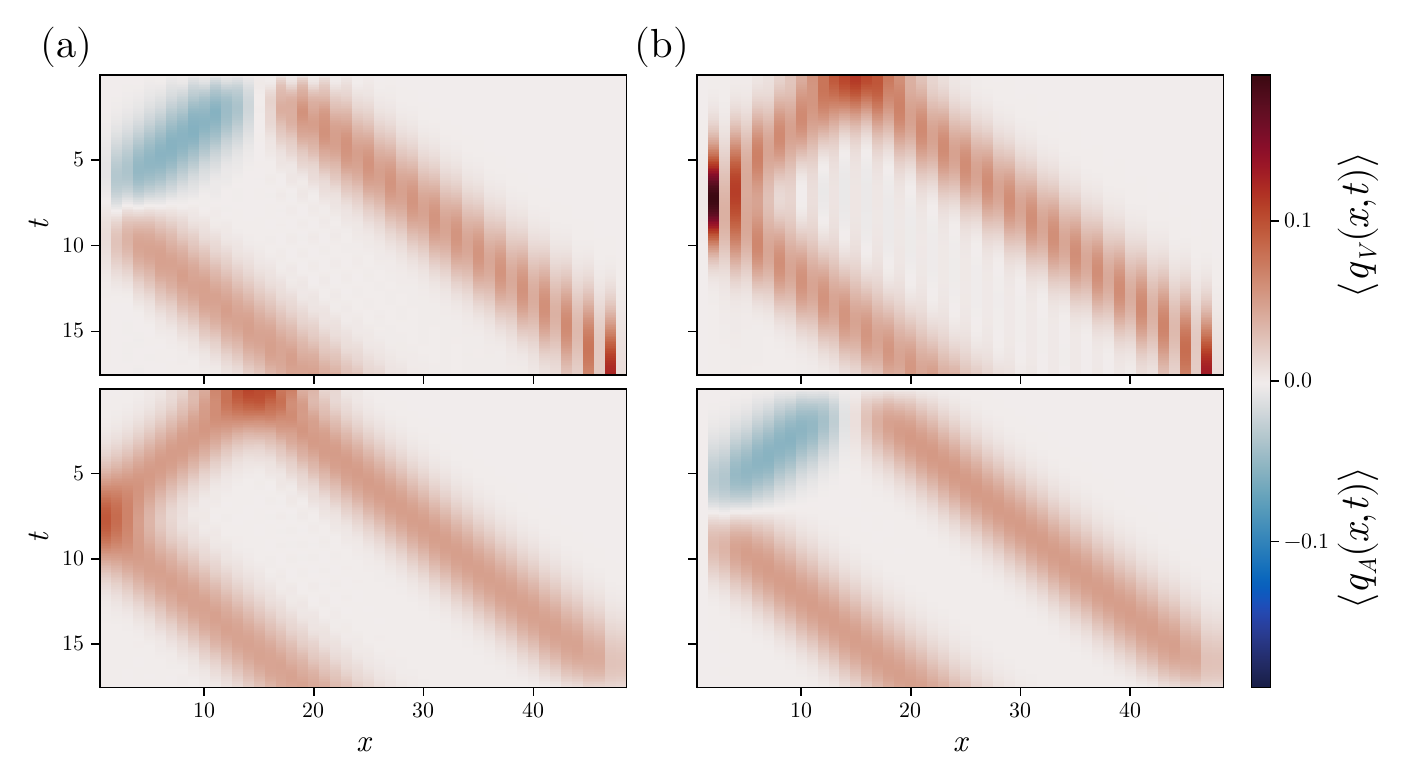}
    \caption{(a) Scattering of an $e^{-i\varphi}$ wavepacket off a $\cos \theta$ wavepacket.
    (b) Scattering of an $e^{i\theta}$ wavepacket off a $\cos \varphi$ condensate.
    Both cases show the predicted scattering behaviour displayed in Table \ref{tab:twist_field_decomposition}.
    The period-2 stripes in the vector charge densities are Friedel oscillations, where the phase is $2k_F = \pi$ \cite{Fabrizio_1995}.}
    \label{fig:1flavour_twistcondensate_twistwp}
\end{figure}

It is worthwhile to investigate the scattering behaviour of twist fields themselves.
In particular, the decomposition of twist fields to chiral fermions, Eq. \ref{eq:bosonisation_convention}, allows us to make predictions on how the former scatter off either $\mathsf{U(1)}_V$- or $\mathsf{U(1)}_A$-symmetric boundary conditions.
Every twist field splits into two chiral halves, a left- and right-moving one.
We expect the wavepacket to split into a left and right ``lump".
Table \ref{tab:twist_field_decomposition} summarises the theoretical expectations of the scattering of twist field wavepackets off normal or Andreev walls.

We numerically check this with two cases for $N_f = 1$: the scattering of an $e^{i\theta}$ wavepacket off a $\cos \varphi$ condensate, and that of an $e^{-i\varphi}$ wavepacket off a $\cos \theta$ condensate.
Figure \ref{fig:1flavour_twistcondensate_twistwp} shows indeed that the twist wavepackets split into a left and right component, and that the left component reflects off the symmetric boundary condition in a manner predicted by Table \ref{tab:twist_field_decomposition}.
The gapless region is notably larger to prevent the right lump from reflecting off the boundary we are not interested in.
By summing up the densities of the left- and right-moving lump, we numerically confirm these charges to be fractional with a value of $\pm \tfrac12$ before and after scattering.

\section{Multi-flavour mass and Andreev bilinear condensates}

In the main text, we chose very specific Hamiltonians to represent the fermion mass and Andreev bilinears for $N_f = 1$ and $N_f = 2$.
We give the most generic condensates here for any $N_f$.
We read off the terms from Table \ref{tab:bosonisation_dictionary} and write them here in the $k_F = \pm \tfrac{\pi}{2}$ conventions of the main text.
For the mass bilinear,
\begin{widetext}
\begin{align}\label{eq:generalmassbilinear}
    H_\text{mass}^{N_f} = \sum_{j=1}^{L_m}(-1)^j \sum_{a,b=1}^{N_f} M_{ab} c^\dagger_{j,a}c_{j,b} \stackrel{\text{JW}}{=} \sum_{j=1}^{L_m}(-1)^j\left(\sum_a\frac{M_{aa}}{2}\left(1+Z^a_j\right) + \frac14\sum_{a\neq b}M_{ab}\,\kappa_a\kappa_b\,\mathcal{P}^{ab}_j\,S^{a,+}_jS^{b,-}_j\right).
\end{align}
\end{widetext}
The matrix $M$ is Hermitian and contains the usual site mass of each flavour on the diagonal.
For $N_f= 1$, $M = (g)$, and only the first term in the spin representation survives.
For $N_f = 2$, we chose $M = gX$ for only cross-flavour interactions.
In this case, $\kappa_1\kappa_2 = i$ and with an extra rotation of flavour-2 spins by $\tfrac{\pi}{2}$ along $z$ we recover the condensate used in the main text.

For the Andreev bilinear, we get
\begin{widetext}
\begin{align}\label{eq:generalandreevbilinear}
    \begin{aligned}
        H_\text{Andreev}^{N_f} &= -\sum_{j=1}^{L_m-1}h_{\mathrm{A},j,j+1}^\mathrm{hop} - \sum_{j=1}^{L_m}h_{\mathrm{A},j}^\mathrm{site}, \\ 
        h_{\mathrm{A},j,j+1}^\mathrm{hop} &=  \sum_{a,b=1}^{N_f}\Delta_{ab}^\mathrm{hop}c^\dagger_{j,a} c^\dagger_{j+1, b} + \mathrm{h.c.} \stackrel{\text{JW}}{=} -\frac{1}{4}\left(\sum_a \Delta_{aa}^{\mathrm{hop}}S_j^{a,+}S_{j+1}^{a,+} - \sum_{a\neq b}\Delta_{ab}^{\mathrm{hop}} \kappa_a\kappa_b \mathcal{P}_j^{ab}Z_j^b S_j^{a, +}S_{j+1}^{b, +} \right) + \mathrm{h.c.},\\
        h_{\mathrm{A},j}^\mathrm{site} &=\sum_{a,b=1}^{N_f}\Delta_{ab}^\mathrm{site}c^\dagger_{j,a} c^\dagger_{j, b} + \mathrm{h.c.} \stackrel{\text{JW}}{=} \frac{1}{4}\sum_{a\neq b}\Delta_{ab}^\mathrm{site} \kappa_a\kappa_b \mathcal{P}_j^{ab} S_j^{a, +}S_j^{b, +} + \mathrm{h.c.}
    \end{aligned}
\end{align}
\end{widetext}
There is an on-site and pairing term.
For $N_f = 1$, there is no on-site interaction and $\Delta^\mathrm{hop} = \Delta$, so only the first term survives in the spin representation.
For $N_f = 2$, we chose $\Delta^\mathrm{hop} = 0$ and $\Delta^\mathrm{site}_{12} = -\Delta^\mathrm{site}_{12} = \tfrac{\Delta}{2}$.
The same rotation is done as in the mass term to recover the Andreev bilinear condensate in the main text.

\end{document}